# Gapless helical edge states without symmetry protection in acoustic metamaterials

Chunbo Hua[1,2†], Yejian Hu[1†], Zhenhang Pu[1†], Ziyi Zhang[1], Xiangru Chen[1], Jiuyang Lu[1], Weiyin Deng[1*], Manzhu Ke[1*] and Zhengyou Liu[1,3*]

[1]Key Laboratory of Artificial Micro- and Nanostructures of Ministry of Education and School of Physics, Wuhan University, Wuhan 430072, China

[2]School of Electronic and Electrical Engineering, Hubei University of Science and Technology, Xianning 437100, China

[3]Institute for Advanced Studies, Wuhan University, Wuhan 430072, China

†These authors contributed equally to this work.

*Corresponding author.

Emails: dengwy@whu.edu.cn; mzke@whu.edu.cn; zyliu@whu.edu.cn

**Abstract**

Helical edge states hold great promise for topological transport, yet realizing robust gapless edge states in classical waves remains challenge due to the absence of spin-1/2 time-reversal symmetry. Recently, altermagnetic materials have provided a route to gapless helical edge states that require no symmetry protection. However, realizing such edge states remains an open problem. Here, by engineering a non-Abelian gauge field in a topological acoustic metamaterial, we propose a novel mechanism without altermagnetic order to realize gapless helical edge states beyond symmetry constraint. With increasing the phase of the SU(2) gauge field, spin-polarized valleys progressively separate, driving the transition from gapped to gapless helical edge states. We experimentally validate this mechanism by observing bulk spin-polarized valleys, gapless helical edge states, and their robustness against perturbations. Our results liberate gapless helical edge states from symmetry constraints and open new opportunities for topological acoustic applications.

# Introduction

Topological insulators, across quantum and classical wave regimes [1-6], have attracted substantial attention, in which topological edge states hold great promise for diverse applications including low-power transport and information processing [7-9]. Among them, helical edge states are characterized by counter-propagating edge channels that carry opposite spins [10-12]. Benefiting from the Kramers degeneracy induced by the spin-1/2 time-reversal symmetry [13], helical edge states are gapless and exhibit strong immunity against structural defects, sharp bends, and local perturbations, effectively suppressing backscattering and energy dissipation [14-20]. Unlike electronic materials, classical wave systems, such as photonic and acoustic metamaterials, naturally lack the spin-1/2 time-reversal symmetry. Consequently, helical edge states for classical waves are fragile and easily gapped [21-24]. While extensive attempts have been made [25-41], weak disorder and defect always open the edge bandgap and obscure ideal helical edge transport, drastically restricting their practical applications [42-47]. Despite significant advances to date, realizing robust gapless helical edge states without symmetry protection remains a longstanding challenge in topological physics.

Very recently, a new route to realize gapless helical edge states has proposed in altermagnetic materials that require no symmetry protection. Altermagnetism exhibits momentum-dependent spin splitting despite having zero net magnetization [48-53]. Beyond its distinctive magnetic properties, altermagnetism has opened new avenues for exploring topological phases, including quantum anomalous Hall and unconventional quantum spin Hall states [54-56]. A new class of gapless helical edge states has emerged in altermagnetic systems, where momentum-separated counterpropagating spin channels suppress hybridization without conventional Kramers protection [57-61]. Although altermagnetic phenomena have very recently been explored in photonic [62-64] and acoustic [65] metamaterials, realizing topological phases with gapless helical edge states in these systems remains challenging. This motivates the search for alternative mechanisms to realize such edge states in metamaterial platforms beyond altermagnetic order.

In this work, we propose a novel mechanism to realize gapless helical edge states in a topological acoustic metamaterial (AM) by engineering an SU(2) gauge field, without relying on altermagnetic order or conventional symmetry protection. SU(2) gauge fields have been shown to provide a powerful tools for engineering band structures [66,67]. Leveraging the macroscopic scale and design flexibility of AMs [3-7,24-35,68-71], we implement the SU(2) gauge field in the bilayer structure through appropriate designed interlayer tubes. The SU(2) gauge field progressively separates the spin-degenerate valleys [Fig. 1(a)] into spin-polarized ones at distinct momenta [Fig. 1(b)]. Since the Berry curvature is concentrated around the spin-polarized valleys, their momentum-space separation drives the two spin edge channels apart. As the valleys become fully separated in momentum space, the hybridization between counterpropagating edge channels is suppressed, allowing the helical edge states to become gapless [Fig. 1(c)]. We first confirm this mechanism using a tight-binding model, then experimentally visualize the separated spin-polarized valleys, observe gapless helical edge states, and demonstrate their robustness against on-site edge potential and random disorder.

## Theoretical model with the SU(2) gauge field

We begin with a modified Kane-Mele model with the SU(2) gauge field [Fig. 2(a)], in which a unit cell comprises two inequivalent sites, denoted by A and B. The SU(2) gauge field is introduced through spin-dependent hopping between neighboring sites, with unitary hopping matrices describing spin rotations. The lattice constant is set to unity. The Hamiltonian reads:

$$
\begin{aligned}
H = {} & t_0 \sum_{<i,j>,\boldsymbol{\delta}_{1,3}} c_i^\dagger s_0 c_j + t_0^{'} \sum_{<i,j>,\boldsymbol{\delta}_2} c_i^\dagger e^{i\theta s_y} c_j \\
& + \frac{t_1}{2} \sum_{\ll i,j \gg,\boldsymbol{a}_2} c_i^\dagger \left( i\nu_{ij} s_y + s_x \right) c_j ,
\end{aligned}
\tag{1}
$$

where $c_i^\dagger$ ($c_i$) denotes the creation (annihilation) operator at lattice site $i$, with the spin degree of freedom implicitly included. The first term describes nearest-neighbor coupling matrix $t_0 s_0$ along the $\boldsymbol{\delta}_1 = (0,1/\sqrt{3})$ and $\boldsymbol{\delta}_3 = (1/2, -\sqrt{3}/6)$ directions.

The second term $t_0^{'}\exp(i\theta s_y)$ is the nearest-neighbor couplings along the $\boldsymbol{\delta}_2 = (-1/2, -\sqrt{3}/6)$ direction with the SU(2) gauge field. Here, $s_0$ is the identity matrix, and $s_i$ ($i = x, y, z$) is Pauli matrix. The third term $t_1(i\nu_{ij}s_y + s_x)/2$ accounts for the next-nearest-neighbor couplings applied solely along the $\boldsymbol{a}_2 = (1/2, -\sqrt{3}/2)$ direction. Under a unitary transformation, this coupling effectively acts as a spin-orbit coupling and a Zeeman field, which respectively opens a bulk band gap and breaks both spin conservation and spin-1/2 time-reversal symmetry (see Supplemental Material S1). $\nu_{ij} = \pm 1$ denote the counterclockwise and clockwise directions, respectively. The $t_0$, $t_0^{'}$, and $t_1$ represent the real hopping amplitudes. Importantly, the SU(2) gauge field is activated by a nonzero non-Abelian hopping phase $\theta$ in the second term.

To reveal the underlying physics of our model, we present in Fig. 2(b) how spin-degenerate valleys are engineered to evolve into spin-polarized ones. As the non-Abelian hopping phase $\theta$ of the SU(2) gauge field increases from zero, the pristine valleys at the $\mathrm{K}$ and $\mathrm{K}'$ points gradually split into spin-polarized ones and progressively separate in momentum space, eventually yielding four inequivalent valleys at distinct momenta ($\mathrm{K}_{\uparrow,\downarrow}$ and $\mathrm{K}_{\uparrow,\downarrow}^{'}$) in the first Brillouin zone. Further details are provided in Supplemental Material S2. In Fig. 2(c), we display the bulk band dispersion along a closed path $\mathrm{A}_1$-$\mathrm{A}_2$-$\mathrm{A}_3$-$\mathrm{A}_4$-$\mathrm{A}_1$ which traverses two valleys (see the inset). The spin polarization is encoded in the colormap, clearly showing that the valleys remain highly spin-polarized despite the absence of spin conservation in the system.

To characterize the nontrivial topological properties of the system, we compute the spin-Chern number [72-74], which is well-defined even in the absence of spin conservation or in spin-1/2 time-reversal symmetry-broken systems. By projecting the Hamiltonian onto the spin space via the spin operator $\tau_y = s_y \otimes I_2$, the Berry curvature is expressed as $\Omega(\boldsymbol{k}) = \Omega_+(\boldsymbol{k}) + \Omega_-(\boldsymbol{k})$, where $\Omega_\pm(\boldsymbol{k})$ denote the spin-dependent Berry curvatures. As illustrated in Fig. 2(d), the Berry curvature is concentrated around the four spin-polarized valleys with opposite signs for opposite spins. Separately integrating $\Omega_{\pm}(\boldsymbol{k})$ over the Brillouin zone yields a spin-Chern number of $C_s = 2$ (see Supplemental Material S3), confirming the topological origin of the system.

The nonzero spin-Chern number ensures the existence of a pair of helical edge states at the system boundary. We calculate the projected band dispersion for zigzag [Fig. 2(e)] and armchair [Fig. 2(f)] ribbons. The two edge-state branches indicated by dotted arrows localize on one ribbon edge (see insets), while the remaining branches localize on the opposite edge. We find the oppositely spin-polarized edge states are completely separated in momentum space, originating from the spin-polarized valleys. Owing to such spectral isolation, the two spin edge channels are fully decoupled, and the helical edge states remain robustly gapless even without symmetry protection. These results reveal a class of gapless helical edge states that are symmetry-free, fundamentally distinct from previously known helical edge states.

## Acoustic realization of spin-polarized valleys

To experimentally implement the modified Kane-Mele model integrated with the SU(2) gauge field, we fabricated a bilayer AM via 3-dimensional printing. For acoustic excitation and detection, small holes were drilled on top of each cavity and sealed with plugs when not in use. Figure 3(a) shows a photograph of the sample, with a unit cell outlined by the solid red line and the lattice constant set to $a = 24\sqrt{3}\,\mathrm{mm}$. The AM unit cell possesses an air-filled internal structure depicted in Fig. 3(b), where the orange and green cavities act as lattice sites and the connecting tubes mediate inter-site couplings. By introducing a layer pseudospin degree of freedom, the coupling matrices are realized by intralayer and interlayer tubes. Specifically, the grey tubes implement identical couplings within each layer, representing $s_0$; the cross-linked cyan tubes introduce opposite interlayer couplings, corresponding to $is_y$ for SU(2) gauge field; the pink tubes enable the interlayer couplings $is_y + s_x$. The bending of the tubes serves to balance the resonant frequencies and control the signs of the couplings [75]. See Supplemental Material S4 for geometrical details.

We first characterize the bulk band structure to reveal the spin-polarized valleys. Figure 3(c) shows the measured isofrequency contours at two valley frequencies: $f_1 = 4.32\ \mathrm{kHz}$ and $f_2 = 4.49\ \mathrm{kHz}$. Four intensity maxima appear in the first Brillouin zone, corresponding to the spin-polarized valleys. Overlaid red (blue) circles mark the simulated positions of the spin-up (spin-down) valleys, in excellent agreement with theory. Figure 3(d) presents the measured bulk bands along white closed path in Fig. 3(c) to show the valley dispersion, overlaid with full-wave simulations (white circles). Two distinct spin-polarized valleys are clearly resolved, with a well-defined gap for acoustic waves. By bulk-edge correspondence, the nontrivial topology of these spin-polarized valleys gives rise to the subsequent observation of gapless helical edge states within the bulk gap.

## Observation of robust gapless helical edge states

We next verify the gapless helical edge states in the bilayer AM. Figures 4(a) and 4(c) show the measured projected band dispersions for the lower and upper zigzag edges, respectively. The colormap represents experimental data, while the shaded regions (bulk) and solid white lines (edge) are full-wave simulations. On each zigzag edge, a pair of counter-propagating edge states is clearly resolved. Remarkably, the two branches on the same edge are fully separated in momentum space. This momentum-space isolation forbids inter-branch scattering and protects the gapless nature of the edge spectrum. Results for armchair edge are provided in Supplemental Material S5.

The spin polarizations of the edge states for lower and upper edges are shown in Figs. 4(b) and 4(d), where solid lines denote simulation results and triangles represent experimental data. The spin polarization is defined as $\langle s_y \rangle = \langle \psi_k | s_y | \psi_k \rangle$, where $\psi_k$ is the eigenpressure of the zigzag edge cavity in AM. On each zigzag edge, the counter-propagating edge states exhibit opposite spin polarizations, reflecting the complete separation of spin edge channels in momentum space. These features collectively establish the observed states as gapless helical edge states with opposite spin polarizations. These edge states originate from the bulk spin-polarized valley splitting, a direct consequence of the SU(2) gauge field induced band engineering.

Subsequently, we examine the robustness of the edge states against on-site edge potential and random disorder perturbations. In AM, the resonant frequency of each cavity serves as the on-site potential in the tight-binding model, which is modulated by the cavity shape. As shown in Fig. 5(a), the on-site edge potential is realized by inserting identical lengthened plugs into the outer cavities along the upper edge. The exceeding part of each plug (highlighted in red cylinders), with a height of $6 \text{ mm}$ and a diameter of $7 \text{ mm}$, directly modifies the cavity geometry. Figures 5(b) and 5(c) present the measured projected band dispersions for the lower and upper zigzag edges, respectively, under the applied on-site edge potential. Despite a slight frequency shift, the edge states remain gapless, confirming their robustness against local perturbations. For comparison, parallel measurements on a control sample without the non-Abelian gauge field (See Supplemental Material S6) reveal a pronounced edge gap that is highly sensitive to perturbations.

We finally investigate the robustness of such edge states against disorder. To this end, we introduce random disorder by lengthening or shortening the plugs in the upper layer of AM, within a region indicated by the green box in Fig. 5(d). The plug height is randomly varied within the range $\mathrm{H_d} \in [-4 \text{ mm}, 4 \text{ mm}]$, as shown by the colormap, thus effectively introducing random on-site disorder. To examine the transport properties of edge states under such disorder, we fix the source at the left side of the green box (red arrow), and probe the acoustic signals over the half-sample region indicated in Fig. 5(d). The measured acoustic pressure fields at $f = 4.45 \text{ kHz}$ are displayed in Fig. 5(e): the upper panel shows the results for the AM without disorder, while the lower panel presents those for the disordered AM. It is shown that the acoustic wave propagation along the edge remains barely affected by the disorder. Figure 5(f) further shows the response spectra measured at the right side of the green box [blue arrows in Fig. 5(e)]. In both cases without and with disorder, the response peaks are consistently located within the bulk band gap (orange), with only a slight reduction in intensity under disorder. These findings demonstrate the intrinsic robustness of the gapless helical edge states against on-site edge potentials and random disorder, in which a resilience conferred by the SU(2) gauge field induced momentum-space separation of spin-polarized valleys.

## Conclusion

We have realized gapless helical edge states without symmetry protection in a bilayer PC, enabled by momentum-space separation of spin-polarized valleys via an SU(2) gauge field. Our work achieves spectrally isolated spin edge channels and establishes a new paradigm for robust wave transport beyond the symmetry constraint, resolving a fundamental question in topological physics for classical waves. The proposed band engineering strategy, based on non-Abelian gauge field, could potentially be extended to three-dimensional systems, offering a new route for uncovering gapless surface Dirac cones in strong topological insulators. Beyond the implementation in PC, our non-Abelian mechanism is widely applicable to other classical wave systems and stimulates applications in wave manipulation.

## Acknowledgments

We thank Prof. Zhongbo Yan for helpful discussions. This work is supported by the National Key R&D Program of China (Nos. 2022YFA1404900, 2022YFA1404500), National Natural Science Foundation of China (Nos. 12374409, 12304539, 12504250, 12574024, 12574484, U25D8001, 12647163), China Postdoctoral Science Foundation (No. 2024M752453), Hubei Provincial Natural Science Foundation of China (No. 2025AFB051), Postdoctor Project of Hubei Province (No. 2025HBBSHCXB015), and Postdoctoral Fellowship Program of CPSF (No. GZB20240575).

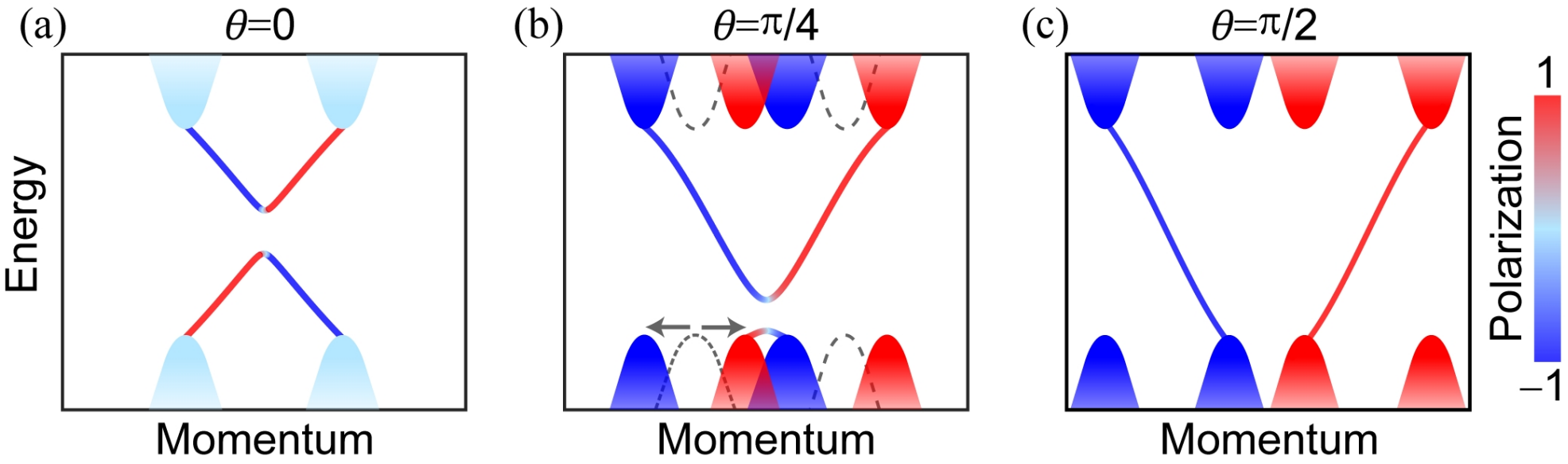

FIG. 1. Gapless edge states enabled by separating spin-polarized valleys under SU(2) gauge fields. (a) In the absence of gauge filed (non-Abelian hopping phase $\theta = 0$), each valley is spin-degenerate. Counter-propagating spin-up and spin-down edge channels cross, yielding a gapped spectrum. (b) Under SU(2) gauge filed ($\theta = \pi/4$), each valley split into spin-polarized ones, as marked by arrows. (c) At $\theta = \pi/2$, the spin-polarized valleys are completely separated in momentum space, decoupling the spin edge channels and yielding a gapless edge spectrum.

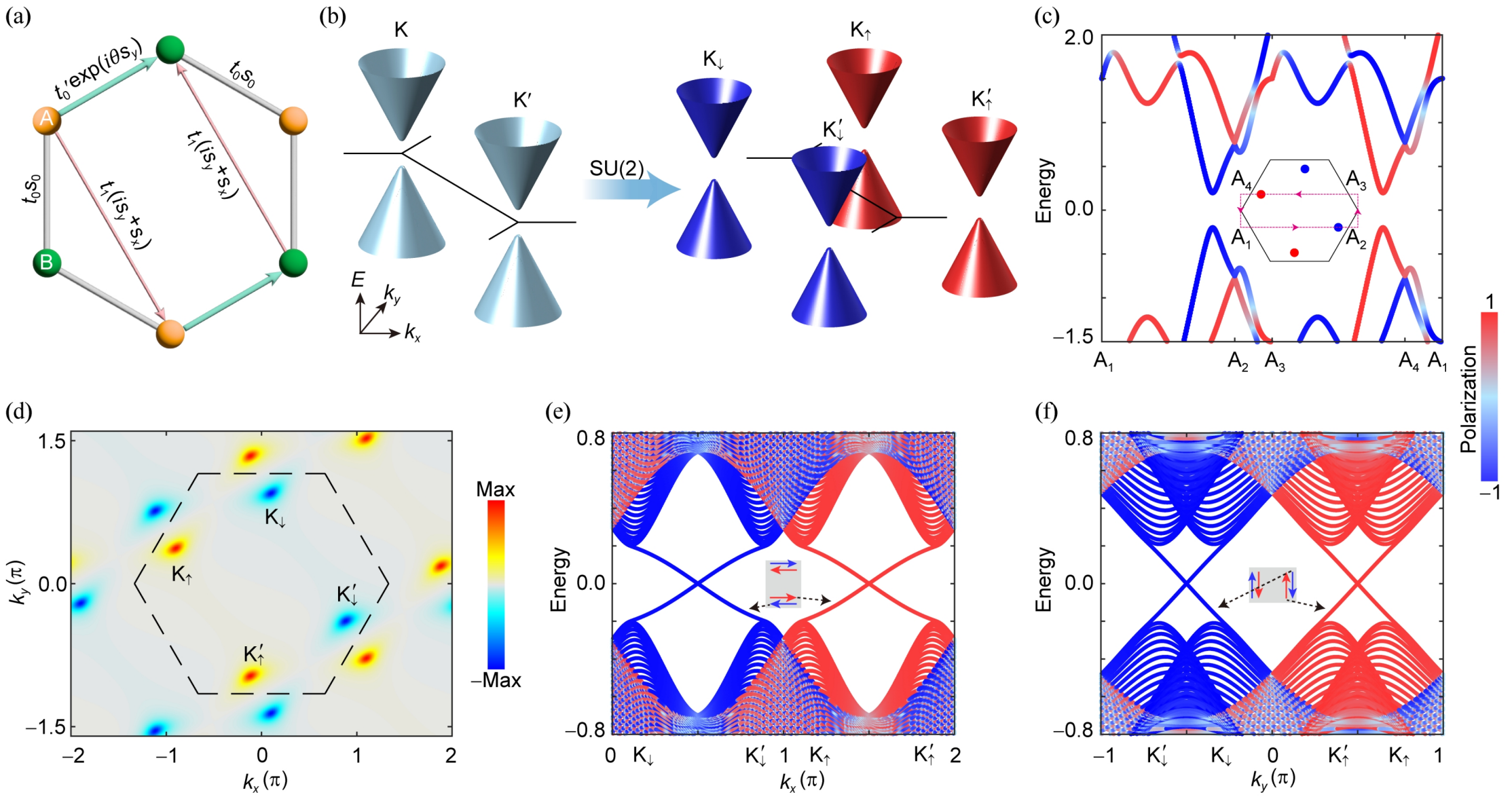

FIG. 2. Spin-polarized valleys and gapless helical edge states from SU(2) gauge field. (a) Schematic of the lattice model, which features hopping matrices $t_0 s_0$, $t_0^{'}\exp(i\theta s_y)$, and $t_1(is_y + s_x)/2$. (b) SU(2) gauge field splits the spin-degenerate valleys into four separated spin-polarized ones. (c) Bulk band structure along the closed path depicted in the inset. (d) Berry curvature distribution in the Brillouin zone (dashed line). The curvature is concentrated around the four spin-polarized valleys. (e) and (f) Projected band dispersions for zigzag (e) and armchair (f) ribbons. Each inset marks a pair of helical edge states. The parameters are chosen as $t_0 = -1$, $t_0^{'} = -0.7$, $\theta = 0.5\pi$, and $t_1 = -0.3$ in (c)-(e).

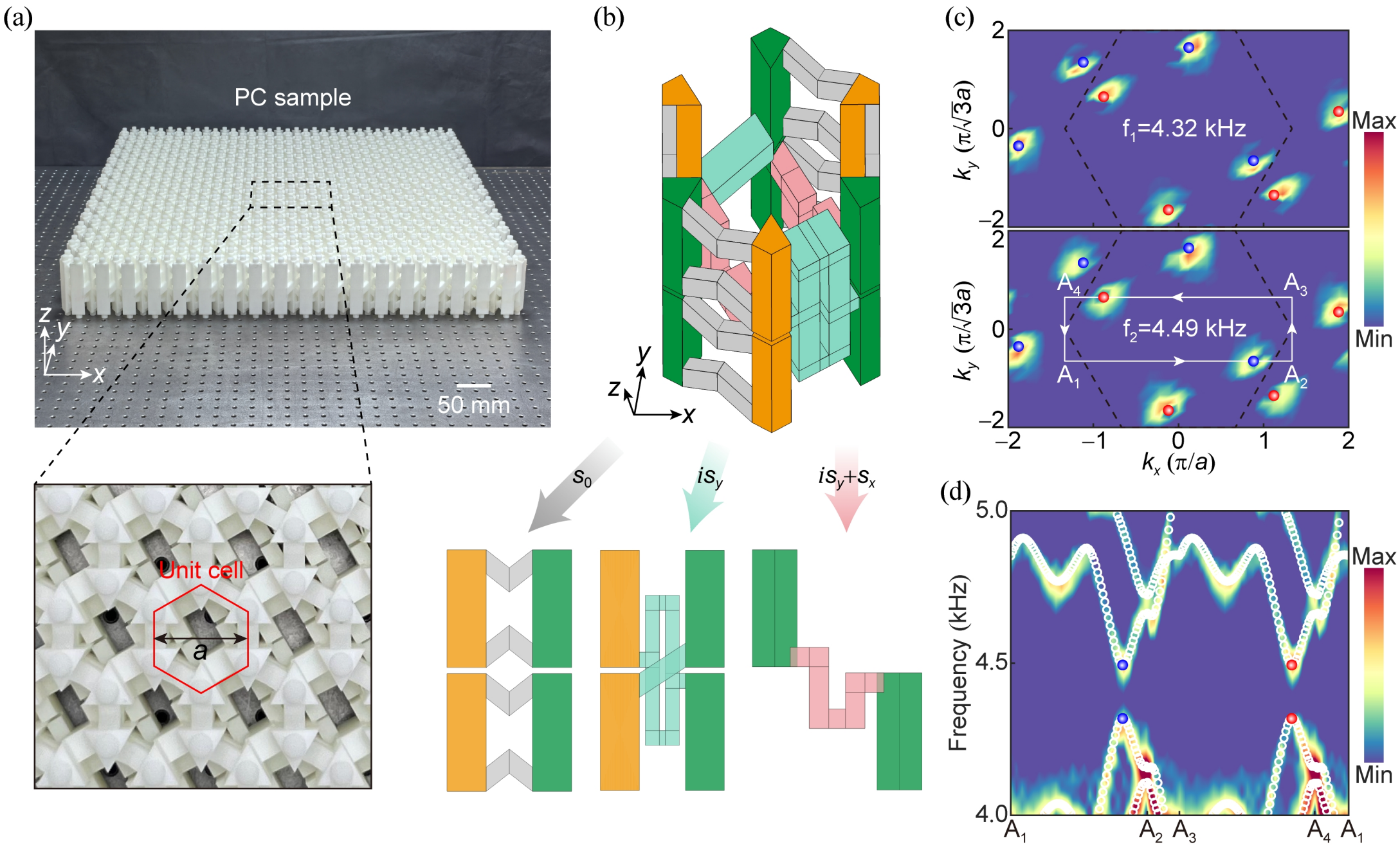

FIG. 3. Observation of spin-polarized valleys in AM with SU(2) gauge field. (a) Photograph of the bilayer AM sample with an enlarged top view. A unit cell is outlined by the red line. (b) Unit cell of the AM. Grey tubes denote identical couplings within each layer, representing $s_0$, cyan tubes encode opposite inter-layer couplings, corresponding to $is_y$ for SU(2) gauge field, and pink tubes implement the inter-layer couplings $is_y + s_x$. (c) Measured isofrequency contours at valley frequencies. Red and blue circles mark the simulated positions of the spin-up and spin-down valleys, respectively. (d) Measured bulk band structure along the closed path in (c), overlaid with full-wave simulations (white circles).

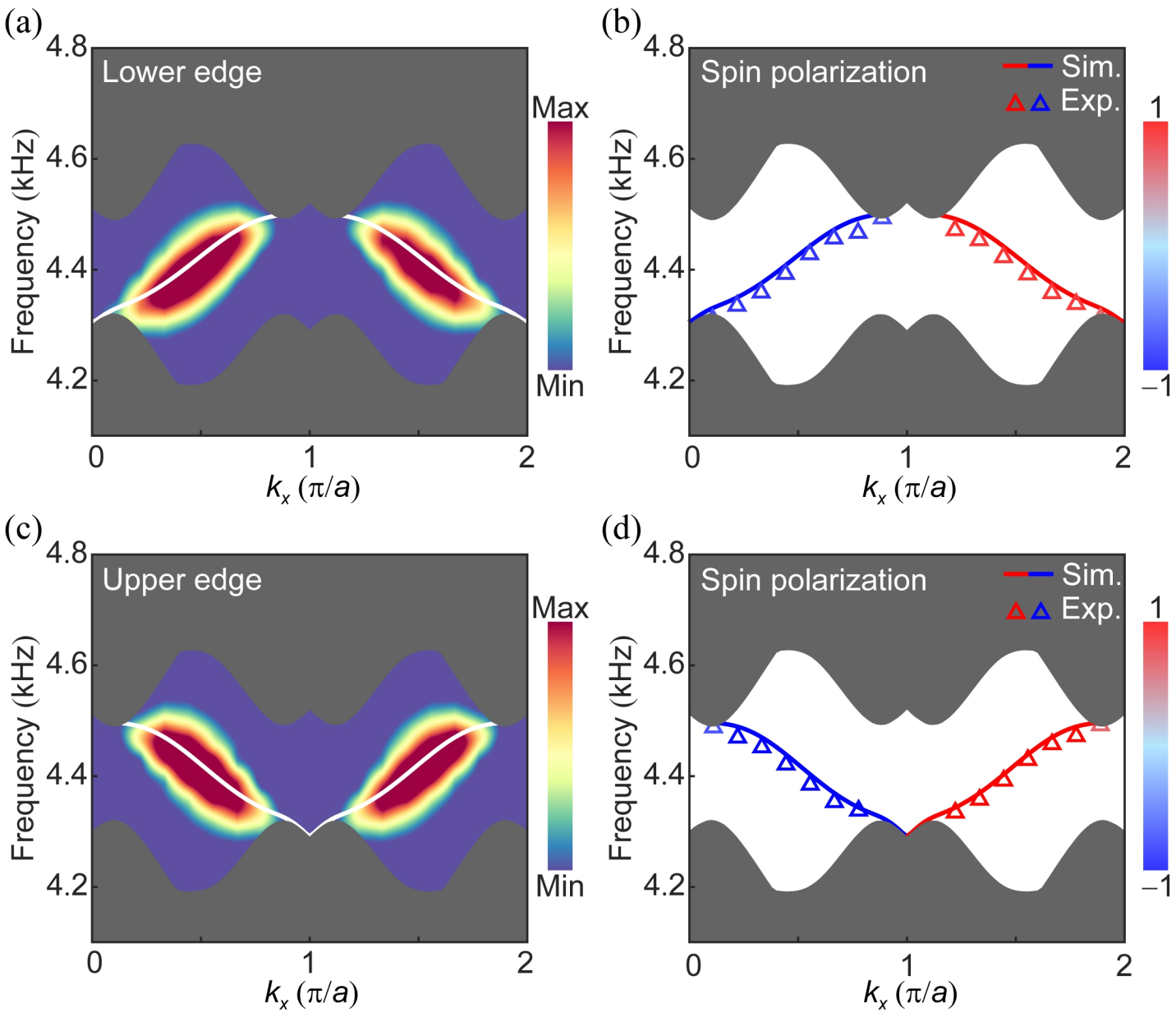

FIG. 4. Observation of gapless helical edge states in AM. (a) and (c) Measured projected band dispersions of the lower and upper zigzag edges, respectively. The shaded regions and the white lines denote simulated bulk and edge states, respectively. (b) and (d) Spin polarizations of the edge states for the lower and upper zigzag edges, respectively. Solid lines denote simulation results, and triangles represent experimental data. A pair of gapless edge states with opposite spin polarizations counter-propagate along the boundary.

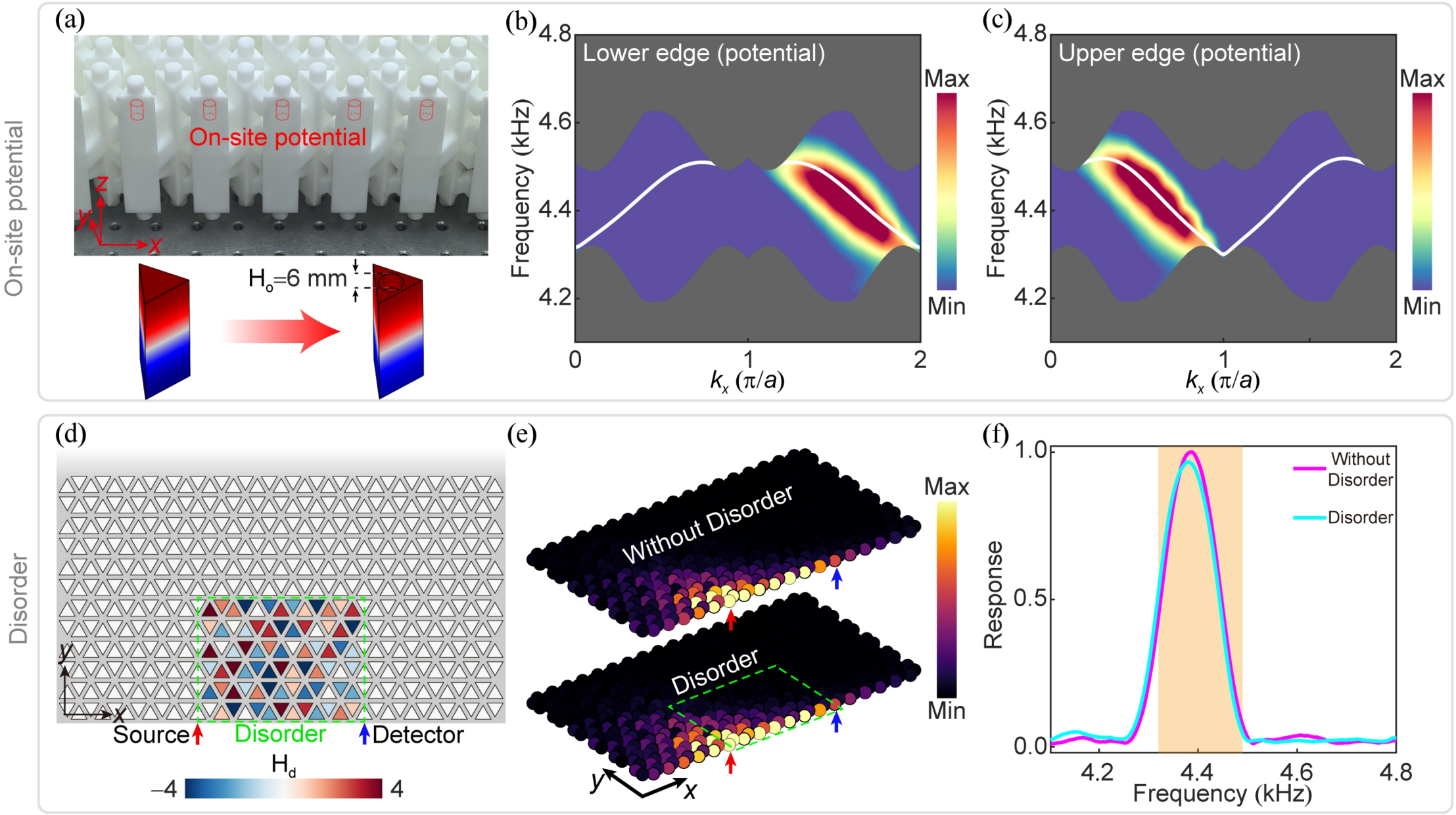

FIG. 5. Robustness of the helical edge states against edge potential and disorder perturbations. (a) Applying on-site edge potential to AM by lengthening the plugs in outer cavities with $\mathrm{H_o} = 6\ \mathrm{mm}$. (b) and (c) Measured projected band dispersion of the lower and upper zigzag edges with edge potential, respectively. The shaded regions and the white lines denote simulated bulk and edge states, respectively. (d) Applying disorder to green box in AM by lengthening or shortening randomly the plugs within $\mathrm{H_d} \in [-4\ \mathrm{mm}, 4\ \mathrm{mm}]$. (e) Measured acoustic pressure fields at $f = 4.45\ \mathrm{kHz}$ without and with disorder. (f) Measured response spectra without and with disorder. The excited and measured sites are labeled by the red and blue arrows in (d) and (e), respectively.